\documentclass[%
 reprint,
 amsmath,amssymb,
 aps,
]{revtex4-2}

\usepackage[dvipsnames]{xcolor}
\usepackage{graphicx}
\usepackage{dcolumn}
\usepackage{bm}
\usepackage{tikz}
\usepackage{pgfplots}
\usepackage{subfigure}
\usepackage{multirow}
\usepackage{diagbox}
\usepackage{makecell} 
\usepackage{booktabs} 
\usepackage{float}
\usepackage{amsthm}
\usepackage{physics}
\usepackage{tabularray}
\usepackage{color} 
\usepackage{algpseudocode}
\UseTblrLibrary{booktabs}
\UseTblrLibrary{diagbox}
\usepackage{fixme}
\usepackage{placeins}

\definecolor{babyblue}{RGB}{131,195,221}
\definecolor{lightblue}{RGB}{48,155,200}
\definecolor{justblue}{RGB}{1,102,169}
\definecolor{deepblue}{RGB}{2,52,107}

\definecolor{babyred}{RGB}{254,134,110}
\definecolor{lightred}{RGB}{252,67,61}
\definecolor{justred}{RGB}{201,24,40}
\definecolor{deepred}{RGB}{111,3,25}

\usepackage[colorlinks,
linkcolor=red,
anchorcolor=blue,
citecolor=green
]{hyperref}

\newtheorem{theorem}{Theorem}
\newtheorem{corollary}{Corollary}

\newcounter{algocount}  
\renewcommand{\thealgocount}{\arabic{algocount}}

\begin{document}

\title{Unraveling the structure of topological entanglement entropy through irreducible correlations}

\author{Le-Yi Lu}

\affiliation{Institute of Physics, Beijing National Laboratory for Condensed
  Matter Physics,\\Chinese Academy of Sciences, Beijing 100190, China}

\affiliation{School of Physical Sciences, University of Chinese Academy of
  Sciences, Beijing 100049, China}

\author{D. L. Zhou} \email[]{zhoudl72@iphy.ac.cn}
	
\affiliation{Institute of Physics, Beijing National Laboratory for Condensed
  Matter Physics,\\Chinese Academy of Sciences, Beijing 100190, China}
	
\affiliation{School of Physical Sciences, University of Chinese Academy of
  Sciences, Beijing 100049, China}

\date{\today}

\begin{abstract}
Topological entanglement entropy is an important tool for probing topological order and its long-range correlations. However, the occurrence of spurious topological entanglement entropy calls for a closer examination of the correlations underlying this quantity. Here, we investigate topological entanglement entropy in stabilizer codes using irreducible correlations and decompose it according to the nonlocality of the underlying correlations. This decomposition reveals how long-range correlations contribute to topological entanglement entropy and how localized long-range correlations give rise to spurious contributions. We further analyze the correlation structure of topological entanglement entropy numerically in selected stabilizer codes.
\end{abstract}

\maketitle

\section{introduction}

Since the concept of topological order was introduced in 1989~\cite{XGWen89,XGWen90}, its characterization and classification have remained central problems in condensed matter physics. From a microscopic perspective, the distinctive properties of topological order, which lie beyond the Landau symmetry-breaking paradigm, originate from the long-range correlations present in the system. These correlations manifest themselves in the entanglement entropy as a subleading term~\cite{AHamRIonPZan05a,AHamRIonPZan05b}. More specifically, the ground-state entanglement entropy of a region $A$ takes the form
\begin{align}
S_A \sim \alpha |\partial A| - \gamma,
\end{align}
where the leading term is proportional to the size of the boundary of $A$, and the constant subleading term $-\gamma$ is known as the topological entanglement entropy (TEE)~\cite{AKitJPre06,MLevXGWen06}.

Although TEE is an important tool for characterizing long-range correlations in topologically ordered systems, its ability to isolate information is subject to limitations. In particular, ground states in topologically trivial phases can exhibit a nonzero TEE~\cite{LZouJHaa16,DJWilADuaMChe19,KKatFGSLBra20}. Such a contribution is referred to as spurious topological entanglement entropy (sTEE). Recent studies have established several properties of sTEE, including its nonnegativity and lower bounds on its value~\cite{IHKimMLevTCLinDRanBWShi23,MLev24}.

The Kitaev toric code~\cite{AKit03} and related stabilizer codes, including bivariate bicycle codes~\cite{SBraAWCroJMGamDMasPRalTJYod24}, provide suitable settings for investigating the origin of sTEE, owing to their relative simplicity and potential applications. Kato and Brandao examined this problem in 2020~\cite{KKatFGSLBra20}. More recently, Chen and collaborators developed a systematic framework for identifying the sources of sTEE in stabilizer systems and proposed techniques for removing these contributions~\cite{PLHanZJLiaYFWanBWYanYFGuYAChe26}.

In this work, we analyze TEE using irreducible correlation (IC). As a quantum-information tool, IC distinguishes correlations within a quantum system according to their degree of nonlocality, thereby providing a framework for decomposing TEE in terms of the nonlocal structure of information. IC has previously been used to characterize long-range entanglement in the Kitaev toric code~\cite{DLZho08,YLiuBZenDLZho16}, and an equivalence between IC and TEE has also been established~\cite{KKatFFurMMur15}. However, this equivalence relies on the assumption of a strictly vanishing correlation length, which does not hold for all stabilizer systems. When certain variants of the Kitaev toric code violate this condition, their IC structure becomes more intricate: long-range local IC emerges alongside short-range local IC and long-range nonlocal IC. Within this more detailed picture provided by the IC framework, we show that sTEE arises directly from the additional localized long-range IC.

In Sec.~II, we review TEE in stabilizer codes. In Sec.~III, we analyze stabilizer codes using IC and characterize their correlation structure. In Sec.~IV, we introduce the concept of irreducible operators to establish a connection between TEE and IC and derive a decomposition of TEE. In Sec.~V, we present the corresponding algorithm and apply it to several examples. Finally, Sec.~VI summarizes our results and discusses their implications.

\section{Topological entanglement entropy in stabilizer codes}

We consider a two-dimensional quantum spin system with qubits placed on the edges of square lattices.The system is governed by a set of commuting local interaction terms $\{S_j\}$, with Hamiltonian
\begin{align}
H=-{\sum}_jS_j.
\end{align}
A representative example is the Kitaev toric code
\begin{align}
H_{TC}=-{\sum}_v\pqty{{\prod}_{l\;\text{s.t.}\;v\in\partial l}X_l}-{\sum}_p\pqty{{\prod}_{l\in\partial p}Z_l},
\end{align}
where $v$ and $p$ run over the vertices and plaquettes of the lattice, respectively. These local interaction terms serve as stabilizer generators and generate the stabilizer group $\mathcal{S}=\langle\{S_j\}\rangle$.

We first recall how to calculate the entanglement entropy in a stabilizer code. Consider an $N$-qubit stabilizer state $\rho=(1/2^n){\sum}_{s\in\mathcal{S}}s$ specified by the stabilizer group $\mathcal{S}$. Its reduced density matrix on a finite region $R$ is
\begin{align}
{\rho}_R=\frac{1}{2^{|R|}}{\sum}_{s\in{\mathcal{S}}_R}s.
\end{align}
Here, ${\mathcal{S}}_R$ denotes the subgroup of stabilizer group whose supports are contained in $R$, namely, ${\mathcal{S}}_R=\{s\in\mathcal{S}\vert \text{supp}(s)\subseteq R\}$. 

Let $\mathcal{S}_R$ be a set of $m$ independent generators $g_1,\dots,g_{m}$. We then have
\begin{align}
\rho_R=\frac{1}{2^{|R|}}\prod_{j=1}^{m}(I_R+g_j)=\frac{1}{2^{|R|-m}}\prod_{j=1}^{m}\frac{I_R+g_j}{2}.
\end{align}
Every operator $P_j=(I_R+g_j)/2$ here is the projector onto the corresponding eigenspace with eigenvalue $g_j=1$. Thus, the reduced density matrix $\rho_R$ is maximally mixed on the common eigenspace of these projectors, and its entanglement entropy is
\begin{align}
S_R=|R|-\log|S_R|.
\end{align}

\begin{figure}
\centering
\includegraphics[width=4.9cm]{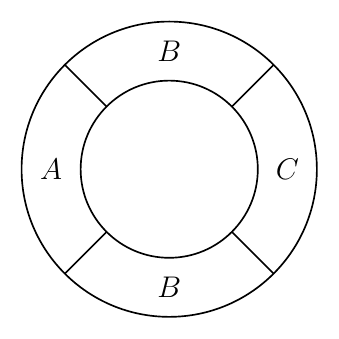}
\caption{The Levin-Wen partition. Deformations that preserve the topology of the partition are allowed.}
\label{fig:L-W partition}
\end{figure}

TEE can be expressed in terms of the conditional mutual information associated with the Levin-Wen partition~\cite{MLevXGWen06} shown in Fig.~\ref{fig:L-W partition}:
\begin{align}
S_{LW}=\frac{1}{2}I(A:C|B)=\frac{1}{2}(S_{AB}+S_{BC}-S_{ABC}-S_B).
\end{align}
This yields the following expression for TEE in terms of the stabilizer group, as obtained by Chen and collaborators~\cite{PLHanZJLiaYFWanBWYanYFGuYAChe26}:

\begin{theorem}\label{theorem1}
For a stabilizer code, the TEE associated with the Levin-Wen partition in Fig.~\ref{fig:L-W partition} is given by
\begin{align}
S_{LW}=\frac{1}{2}\log \abs{\frac{{\mathcal{S}}_{ABC}}{{\mathcal{S}}_{AB}{\mathcal{S}}_{BC}}}.
\end{align}
Here, ${\mathcal{S}}_{ABC}=\{s\in\mathcal{S}\vert \text{supp}(s)\subseteq ABC\}$, and likewise for ${\mathcal{S}}_{AB}$ and ${\mathcal{S}}_{BC}$. Therefore, TEE extracts the logarithm of the cardinality of the quotient group ${\mathcal{S}}_{ABC}/{\mathcal{S}}_{AB}{\mathcal{S}}_{BC}$.
\end{theorem}

\section{Irreducible correlation in stabilizer codes}

IC provides an entropy-based classification of nonlocal information, with its development tracing back to the work of Linden and collaborators in 2002~\cite{NLinSPopWKWoo02}. Based on the maximum entropy principle, IC quantifies the nonlocal information present at different orders.

Now we introduce the definition of irreducible correlation of order $k$ ($k$-IC) in an $n$-qubit system~\cite{DLZho08}. Let $\rho$ be the density matrix of the system. For a positive integer $k \leq n$, define the following set of $n$-qubit density matrices:
\begin{align}
R^k_{\rho}=\{\sigma|{\sigma}_{\omega}={\rho}_{\omega},\;\forall\;\text{subsystem}\;\omega\;\text{s.t.}\;|\omega|=k\}.
\end{align}
We know that reconstructing a density matrix requires knowledge of all its reduced density matrices. The set $R^k_{\rho}$ contains all $n$-qubit density matrices compatible with the $k$-qubit reduced density matrices of the original state. In addition to the information localized on $k$ qubits, the states in $R$ also carry higher-order information. This higher-order information, which is not captured by the $k$-qubit reduced density matrices, can be quantified using the von Neumann entropy because it reduces uncertainty. To characterize the information carried by the $k$-qubit reduced density matrices, we select the state in $R$ that maximizes the entropy:
\begin{align}
{\rho}^{(k)}&={\arg\max}_{\sigma\in R^k_{\rho}}S(\sigma),\\
S^{(k)}&=S({\rho}^{(k)}).
\end{align}
As $k$ increases, $S^{(k)}$ decreases, reaching zero at $k=n$. This reduction in uncertainty results from the inclusion of additional nonlocal information. The decrease therefore quantifies the nonlocal information contributed at order $k$, defining the $k$-IC:
\begin{align}
C^{(k)}=S^{(k-1)}-S^{(k)}.
\end{align}
The total IC is correspondingly given by
\begin{align}
C^T={\sum}^n_{k=2}C^{(k)}=S^{(1)}-S^{(n)}.
\end{align}
For most systems, calculating IC directly from its definition is difficult. For stabilizer states, however, an explicit result follows from the theorem established by Zhou~\cite{DLZho08}:

\begin{theorem}\label{theorem2}
With the notation introduced above, the $k$-IC of a stabilizer state is
\begin{align}
C^{(k)}=|G_k|-|G_{k-1}|,
\end{align}
where $G_k$ denotes a generating set for the elements of $S$ supported on at most $k$ qubits. The difference between the cardinality of $G_k$ and $G_{k-1}$ is precisely the $k$-IC.
\end{theorem}

For ${\mathcal{S}}^{(n)}=\mathcal{S}$, the generating set $G_n$ is precisely the stabilizer-code generating set $\{S_j\}$. Thus, for any $k \leq n$, a subset of $\{S_j\}$ can be selected to generate ${\mathcal{S}}^{(k)}$. From the perspective of Theorem~\ref{theorem2}, calculating the IC structure therefore reduces to counting stabilizer-code generators. In this work, we call the correlation associated with an operator local if that operator can be generated by the given stabilizer generators. Operators associated with nonlocal correlation require an extension of this generating set. The distinction between these two types of correlation will become clear in the examples below.

Let $k_{\max}$ denote the largest weight among the stabilizer-code generators. We then find $C^{(k>k_{\max})}=0$. For example, the toric code defined on the infinite plane has nonzero IC only at $k_{max}=4$. Although stabilizer codes defined by local interactions generally have a more complex IC structure, we can always use $k_{\max}$ to separate this structure into short-range local IC and long-range nonlocal IC.
\begin{figure}
\centering
\includegraphics[width=8.5cm]{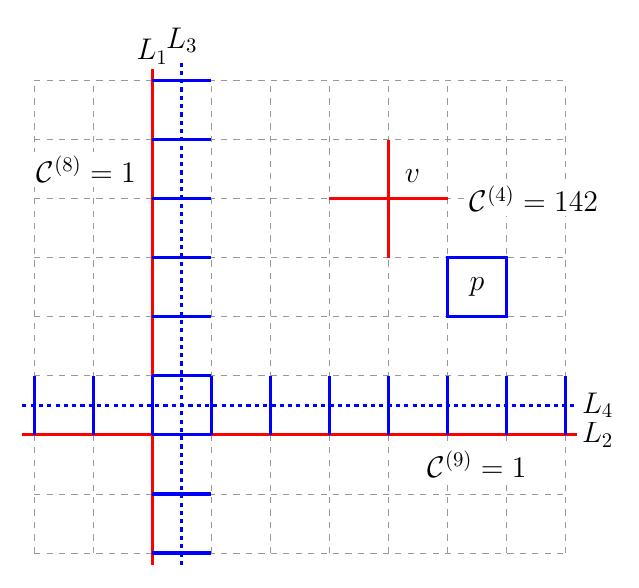}
\caption{The toric code defined on an $8 \times 9$ lattice with periodic boundary conditions. Red and blue links indicate the action of $Z$ and $X$ operators, respectively. The degenerate ground states of this model can be distinguished using either the loop operators $\{L_1,L_2\}$ or the dual loop operators $\{L_3,L_4\}$. In either case, one logical operator contributes to $C^{(8)}$ and one to $C^{(9)}$. The value of $C^{(4)}$ is given by the number of independent stabilizer generators.}
\label{fig:PBC toric-code}
\end{figure}

We next consider the case of a degenerate ground space, where we use logical operators to label the degenerate ground states. Denoting the centralizer of the stabilizer group $\mathcal{S}$ by $Z(\mathcal{S})=\{\text{operator}\;O\;|\;[O,s]=0,\;\forall s\in\mathcal{S}\}$, the logical operators are described by the quotient group $L(\mathcal{S})=Z(\mathcal{S})/\mathcal{S}$. Since $[l]\in L(\mathcal{S})$ is an equivalence class of operators, we conventionally refer to a representative $l$ of $[l]$ as a logical operator. We select a set of logical operators $\{l_k\}$ from $L(\mathcal{S})$ that can be used to distinguish all the degenerate ground states. This is equivalent to extending the stabilizer group as $\mathcal{S}=\langle\{S_j\}\rangle\mapsto\mathcal{S}'=\langle\{S_j\},\{l_k\}\rangle$. The stabilizer state is then given by
\begin{align}
{\rho}_s=\frac{1}{2^n}{\sum}_{s\in\mathcal{S}'}s .
\end{align}
Since the logical operators $l\notin\mathcal{S}$ cannot be generated by the generators $\{{\mathcal{S}}_j\}$, their inclusion introduces additional IC. As an example, for the toric code defined on an $8 \times 9$ lattice with periodic boundary conditions, IC arises from both the stabilizer generators and the nontrivial closed loops, as shown in Fig.~\ref{fig:PBC toric-code}. Intuitively, the long-range IC in a stabilizer code originates from its logical operators. Indeed, for stabilizer codes designed to protect against local noise through nonlocal logical operators, a gap separates the short-range and long-range IC.

\section{Topological entanglement entropy as irreducible correlation}

\subsection{Irreducible operators}

To characterize TEE in stabilizer-code systems using IC, we need to calculate logical operators defined on the subsystems specified by the Levin-Wen partition. This requires several subtle conceptual distinctions. To clarify these points, we introduce index sets $\alpha$ and $\beta$ to classify the stabilizer generators $\{S_j\}$: if $\text{supp}(S_j)\subseteq R$, then $j\in\alpha$; if $\text{supp}(S_j)\cap R\neq\emptyset$, then $j\in\beta$. Clearly, $\alpha\subseteq\beta$. Intuitively, the logical operators contributing nonlocal correlation within a finite region $R$ are the operators $l$ ($\text{supp}(l)\subseteq R$) that satisfy $[l,S_j]=0,\;\forall j\in\alpha$ but cannot be generated by ${\{S_j\}}_{j\in\alpha}$. In fact, however, this set of operators also contains a number of ``spurious signals'' arising from local correlation. As we will see below, these signals originate either from the condensation of anyonic excitations at the boundary or from long-range local correlation introduced by the stabilizers themselves.

Calculating the IC structure using Theorem~\ref{theorem2} raises the question of which stabilizer generators can generate a given operator. This question is important because these generators do not necessarily contribute equally to the IC. Consequently, when operators are restricted to a specified region---here, the region defined by the Levin-Wen partition---the absence of certain stabilizer generators may give rise to various forms of long-range correlation.

Consider a stabilizer code specified by the stabilizer group $\mathcal{S}$ and an operator $s\in\mathcal{S}$. Denote the restriction of $s$ to a subregion $R$ by $s_R$\footnote{The operator $s_R$ is defined on the region $\text{supp}(s)\cap R$ so that $s_R$ and $s$ have the same action within $\text{supp}(s)\cap R$. In the following discussion, we consider $s_R$ in general terms as an operator satisfying the condition $\text{supp}(s_R)\subseteq R$, without reference to $s$ or to the relation between $s_R$ and $s$.}. Clearly, $[s_R,S_j]=0,\;\forall j\in\alpha$. If $s_R$ can be generated by ${\{S_j\}}_{j\in\alpha}$, it does not introduce any possible nonlocal correlation, since no further extension of ${\{S_j\}}_{j\in\alpha}$ is required to generate $s_R$. Operators $s_R$ that may contribute nonlocal correlation cannot be generated by ${\{S_j\}}_{j\in\alpha}$. Using ${\{S_j\}}_{j\in\beta}$, we classify these operators into the following three types:

\textit{1. If there exists $i\in\beta$ such that $[s_R,S_i]\neq0$ for an operator $s_R$, we call it a type-I operator. Since its contribution originates from boundary anyon condensation, detected here through ${\{S_j\}}_{j\in\beta}$, all correlation generated by a type-I operator is local.}

\textit{2. If an operator $s_R$ satisfies $[s_R,S_j]=0,\;\forall j\in\beta$ and can be generated by ${\{S_j\}}_{j\in\beta}$, we call it a type-II operator. Type-II operators can exert a hidden action on some qubits outside its support, which is precisely why it cannot be generated by ${\{S_j\}}_{j\in\alpha}$. However, by extending the set $\alpha$ to $\beta$, a type-II operator can be decomposed into local operators. The correlation it generates is therefore still local.}

\textit{3. If an operator $s_R$ satisfies $[s_R,S_j]=0,\;\forall j\in\beta$ and cannot be generated by ${\{S_j\}}_{j\in\beta}$, we call it a type-III operator. The correlation generated by a type-III operator is strictly nonlocal.}

Calculating the IC structure yields a large number of type-I operators\footnote{For the toric code, as the region $R$ is enlarged without changing its topology, the number of type-III operators remains unchanged, the number of type-II operators exhibits limited growth, and the number of type-I operators grows polynomially with $|\partial R|$.}, which contribute both short-range and long-range correlation. We treat type-I operators as a background that does not contribute to TEE. Accordingly, all subsequent discussion of ``correlation'' refers to type-II and type-III operators, excluding type-I operators.

Type-II operators generate local correlation, whereas type-III operators generate nonlocal correlation. We distinguish between these two types through the extension ${\{S_j\}}_{j\in\alpha}\mapsto{\{S_j\}}_{j\in\beta}$ of the stabilizer generators. Note that this distinction concerns the operators rather than the correlation they generate: from the perspective of correlation, type-III operators may also generate the local correlation associated with type-II operators. Fortunately, an algorithm can always separate out the ``purely'' nonlocal correlation from type-III operators. For convenience, we refer to type-II and type-III operators collectively as irreducible operators.

\subsection{From topological entanglement entropy to irreducible correlation}

For a given region $R$, define $C_R=\{\text{operator}\;O\;|\;\text{supp}(O)\subseteq R\;\text{and}\;[O,S_j]=0,\;\forall j\in\beta\}$ to exclude type-I operators. At the level of sets, we clearly have ${\mathcal{S}}_{ABC}\subseteq C_{ABC}$. By Theorem~\ref{theorem1}, operators $s$ satisfying $s\in{\mathcal{S}}_{ABC}$ and $s\notin{\mathcal{S}}_{AB}{\mathcal{S}}_{BC}$ contribute to TEE. We denote the set of these operators by ${\mathcal{O}}_{TEE}\subseteq{\mathcal{S}}_{ABC}$ and the set of irreducible operators in $C_{ABC}$ by ${\mathcal{O}}_{ir}\subseteq C_{ABC}$. For any $s\in C_{ABC}\setminus {\mathcal{O}}_{ir}$, there always exists $\gamma\subseteq\alpha$ such that $s={\prod}_{j\in\gamma}S_j$. The stabilizer $S_j$ here belongs to either ${\mathcal{S}}_{AB}$ or ${\mathcal{S}}_{BC}$,\footnote{Here, we assume that the spatial extent of each stabilizer support is sufficiently small compared with the size of the region $ABC$.} and hence $(C_{ABC}\setminus {\mathcal{O}}_{ir})\cap{\mathcal{S}}_{ABC}\subseteq {\mathcal{S}}_{ABC}\setminus {\mathcal{O}}_{TEE}$, or equivalently, ${\mathcal{O}}_{TEE}\subseteq {\mathcal{O}}_{ir}$.

If we further strengthen ${\mathcal{S}}_{ABC}\subseteq C_{ABC}$ to ${\mathcal{S}}_{ABC}=C_{ABC}$, which can be achieved by imposing the topological order condition $Z(\mathcal{S})=\mathcal{S}$~\cite{SBraMBHasSMic10,JHaa13}, we obtain the following theorem.

\begin{theorem}\label{theorem3}
Every element $s$ of ${\mathcal{S}}_{ABC}\setminus{\mathcal{O}}_{TEE}$ can be written in the form $s=s's'',s'\in{\mathcal{S}}_{AB},s''\in{\mathcal{S}}_{BC}$. If $s'\in{\mathcal{S}}_{AB}$ cannot be generated by ${\{S_j\}}_{j\in\alpha}$, we write $s\in H_{AB}$; if $s''\in{\mathcal{S}}_{BC}$ cannot be generated by ${\{S_j\}}_{j\in\alpha}$, we write $s\in H_{BC}$. Then, when ${\mathcal{S}}_{ABC}=C_{ABC}$ holds, we have ${\mathcal{O}}_{ir}={\mathcal{O}}_{TEE}\cup(H_{AB}\cup H_{BC})$.\\
\textbf{Proof.}
For any $s\in{\mathcal{O}}_{ir}^c$, we have $s\in{(H_{AB}\cup H_{BC})}^c$, because $s\in H_{AB}$ implies $s\in {\mathcal{O}}_{ir}$. The same argument applies if $s\in H_{BC}$ holds instead. Since ${\mathcal{O}}^c_{ir}\subseteq{\mathcal{O}}^c_{TEE}$, we obtain ${\mathcal{O}}^c_{ir}\subseteq{\mathcal{O}}^c_{TEE}\cap{(H_{AB}\cup H_{BC})}^c$. Conversely, ${\mathcal{O}}^c_{TEE}\cap {(H_{AB}\cup H_{BC})}^c\subseteq{\mathcal{O}}^c_{ir}$ is immediate, and hence ${\mathcal{O}}^c_{ir}={\mathcal{O}}^c_{TEE}\cap{(H_{AB}\cup H_{BC})}^c$, or equivalently, ${\mathcal{O}}_{ir}={\mathcal{O}}_{TEE}\cup(H_{AB}\cup H_{BC})$.
\end{theorem}

We further obtain the following corollary.

\begin{corollary}\label{corollary1}
When ${\mathcal{S}}_{ABC}=C_{ABC}$ holds, we have ${\mathcal{S}}_{ABC}/{\mathcal{O}}^c_{TEE}\cong(C_{ABC}/{\mathcal{O}}^c_{ir})/[({\mathcal{O}}^c_{ir}\cup H)/{\mathcal{O}}^c_{ir}]$.\\
\textbf{Proof.}
Let $H=H_{AB}\cup H_{BC}$. Theorem~\ref{theorem3} then gives ${\mathcal{O}}_{ir}={\mathcal{O}}_{TEE}\cup H$, and further, ${\mathcal{O}}^c_{TEE}={\mathcal{O}}^c_{ir}\cup H$\footnote{This follows from ${\mathcal{O}}_{TEE}\cap H=\emptyset$.}. The group homomorphism $\pi:C_{ABC}/{\mathcal{O}}^c_{ir}\rightarrow{\mathcal{S}}_{ABC}/{\mathcal{O}}^c_{TEE},s{\mathcal{O}}^c_{ir}\mapsto s{\mathcal{O}}^c_{TEE}$ has kernel $\text{ker}\pi={\mathcal{O}}^c_{TEE}/{\mathcal{O}}^c_{ir}$, so the first isomorphism theorem gives ${\mathcal{S}}_{ABC}/{\mathcal{O}}^c_{TEE}\cong(C_{ABC}/{\mathcal{O}}^c_{ir})/({\mathcal{O}}^c_{TEE}/{\mathcal{O}}^c_{ir})=(C_{ABC}/{\mathcal{O}}^c_{ir})/[({\mathcal{O}}^c_{ir}\cup H)/{\mathcal{O}}^c_{ir}]$.
\end{corollary}

Corollary~\ref{corollary1} allows us to view IC as the result of extending TEE via the quotient group $[({\mathcal{O}}^c_{ir}\cup H)/{\mathcal{O}}^c_{ir}]$. Fortunately, the Levin-Wen partition can be deformed without changing its topology. In most cases, we can therefore choose a different region such that $H=H_{AB}\cup H_{BC}=\emptyset$, thereby establishing an exact equivalence between IC and TEE.

By examining all operators that contribute to TEE in the Levin-Wen partition within the IC framework, we can identify sTEE by distinguishing long-range local correlation from other long-range correlation within IC. As a result, the presence of sTEE gives rise to an additional component, the long-range local IC in the gap between short-range local IC and long-range nonlocal IC. Long-range local IC is not a topological invariant and therefore cannot capture information such as excitation types. In other words, it corresponds to sTEE within TEE.

\section{Algorithms}

\subsection{Laurent polynomials and the stabilizer module}

The polynomial representation introduced by Haah~\cite{JHaa13} has been an important tool for studying translation-invariant stabilizer codes and serves as the starting point for our algorithm design.

Let $\mathcal{P}$ denote the Pauli group. After quotienting out the phase factors, the resulting Pauli group $\mathcal{V}=\mathcal{P}/\langle i\rangle$ is abelian. This allows us to regard $\mathcal{V}$ as a vector space over $\mathbb{Z}_2$. For a single qubit, $I=(00),X=(10),Z=(01),Y=(11)$, so multiplication of Pauli operators corresponds to addition of their associated vectors. The multiqubit case is obtained by taking direct products of single-qubit Pauli operators, corresponding to direct sums of the associated vectors.

Now suppose that the qubit system under consideration is described by an abelian group $A$. The action of the corresponding Laurent ring $R$ on $\mathcal{V}$ makes $\mathcal{V}$ an $R$-module, called the Pauli module. Consider, for example, a two-dimensional translation-invariant qubit system. The group $A={\mathbb{Z}}^2$ has generators $\pm 1$ in each of the two directions, and we therefore use the Laurent ring $R={\mathbb{Z}}_2[x^{\pm},y^{\pm}]$ to encode translations. Let $v_{i,j}$ denote the vector representing a Pauli operator at $(i,j)$. The action of the Laurent ring through translations, ${\sum}_{m,n}c_{mn}x^my^nv_{i,j}={\sum}_{m,n}c_{mn}v_{i+m,j+n}$, defines the corresponding Pauli module. Taking the Pauli-operator vector $v_{0,0}={[v^X,v^Z]}^{T}(v^X,v^Z=0,1)$ at $(0,0)$ as a reference, we can use the action of $R$ to write any $v_{i,j}$ as
\begin{align}
v_{i,j}=x^iy^jv_{0,0}&=x^iy^j\begin{bmatrix}v^X\\v^Z\end{bmatrix}=\begin{bmatrix}x^iy^jv^X\\x^iy^jv^Z\end{bmatrix}.
\end{align}
In this way, any Pauli operator can be represented as a two-component vector over $R={\mathbb{Z}}_2[x^{\pm},y^{\pm}]$, including the stabilizer-code generators $\{S_j\}$. The submodule of the Pauli module generated by the distinct types of stabilizer generators---those that cannot be obtained from one another by translation---is called the stabilizer module. This is the stabilizer group $\mathcal{S}$ in the module representation.

We also need to describe the commutation relations between Pauli operators. This can be achieved by introducing the following symplectic form $\lambda$:
\begin{align}
\lambda=\begin{bmatrix}0&I\\-I&0\end{bmatrix}.
\end{align}
Here, $I$ is the identity matrix, whose size depends on the dimension of the Pauli-operator vectors. The commutation relation between the Pauli operators represented by $v_1,v_2\in\mathcal{V}$ is then determined by $\tr(v^{\dagger}_1\lambda v_2)$: the operators commute if the result is zero and anticommute otherwise. $\dagger$ denotes matrix transposition together with inversion of every element of $A$, namely, $x^r\mapsto x^{-r}$, while $\text{tr}(\cdot)$ extracts the constant coefficient of the Laurent polynomial $v^{\dagger}_1\lambda v_2$. The coefficients of the nonconstant terms in $v^{\dagger}_1\lambda v_2$ encode further details of the noncommutation between the two operators, specifying which translations of one operator make it anticommute with the other.

Within this framework, problems concerning stabilizer codes can be reformulated as ring-theoretic problems over Laurent polynomial rings. Examples include the extraction of topological data~\cite{ZJLiaYJXuJTIosYAChe24} and boundary anyon condensation~\cite{ZJLiaBWYanJTIosYAChe24}. Existing Gr\"obner basis methods~\cite{HMMol88,KRAbdDKap88} also allow these problems to be addressed directly using computational algebra.

\subsection{Numerical algorithm for irreducible correlation}

\begin{figure}
\centering
\includegraphics[width=10cm]{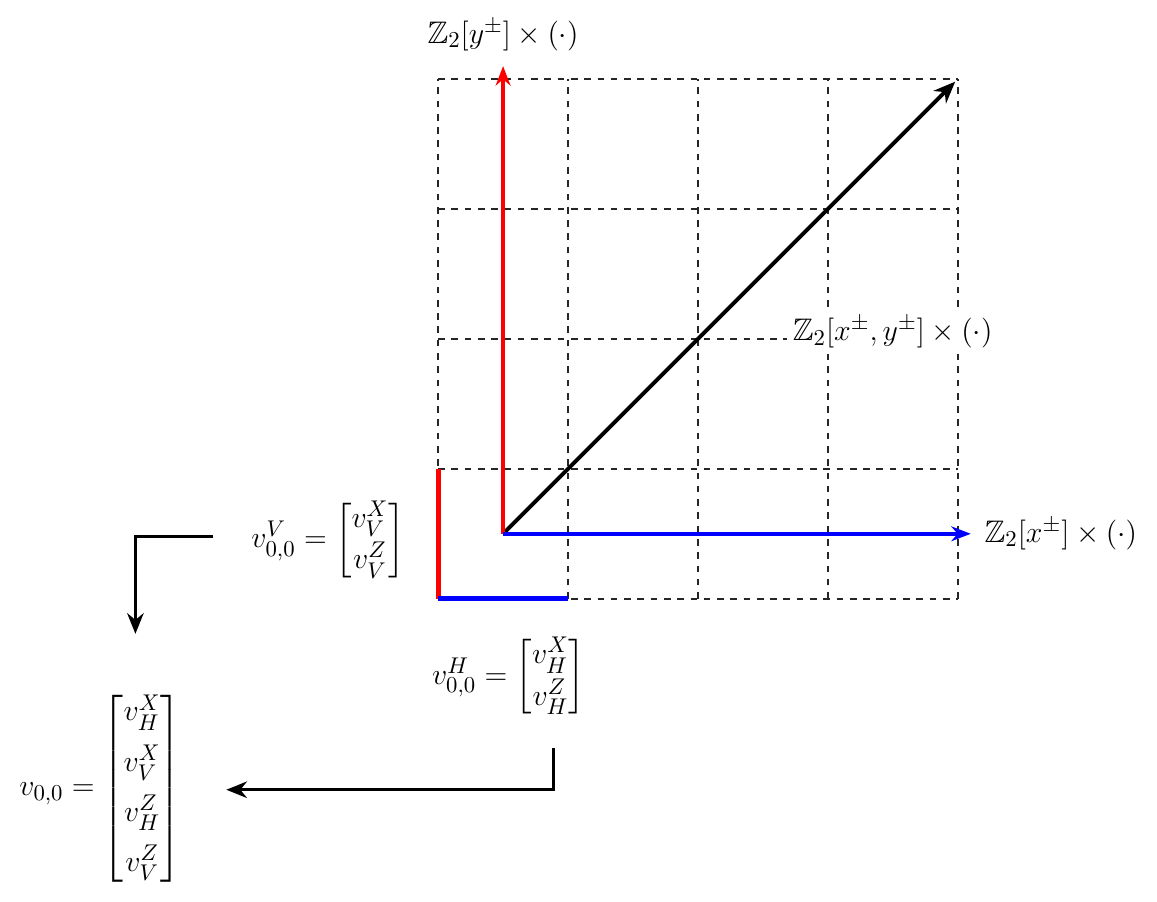}
\caption{Pauli-operator vectors on a square lattice. Here, $v_{0,0}={[v^X_H,v^X_V,v^Z_H,v^Z_V]}^T$ is a four-component vector over $\mathbb{Z}_2$ that encodes whether $X$ operator and $Z$ operator act on each of the two reference qubits, which correspond to the red and blue links in the figure. For the qubit on the blue link, $v^X_H$ and $v^Z_H$ indicate whether $X$ operator and $Z$ operator act on that qubit, respectively. The same interpretation applies to the qubit on the red link. The Laurent ring $R={\mathbb{Z}}_2[x^{\pm},y^{\pm}]$ encodes translations of these operators, so any Pauli operator on the lattice can be represented by a four-component vector over the Laurent ring.}
\label{fig:OpVec}
\end{figure}

In variants of the toric code, qubits are placed on edges rather than vertices. Consequently, $\mathbb{Z}^2$ translations divide the qubits into two equivalence classes, corresponding to horizontal and vertical links of the lattice, respectively. The reference Pauli-operator vector is therefore a four-component vector associated with two qubits. As illustrated in Fig.~\ref{fig:OpVec}, we combine the Pauli-operator vectors for the two equivalence classes into a single operator vector.

Our task is to calculate the IC structure within a subregion specified by the Levin-Wen partition. However, the subregion itself restricts certain translations of the stabilizers, complicating both analytical and computational algebra calculations of IC. These potential mathematical difficulties do not compromise the conceptual simplicity of IC, and the results can therefore be obtained readily through numerical calculations.

\bigskip

\par\noindent\rule{\linewidth}{0.8pt}\par
\vspace{0.3em}

\refstepcounter{algocount}
\textbf{Algorithm \thealgocount: Calculating the IC structure of a stabilizer code}\label{alg:1}
\par

\vspace{0.2em}
\noindent\rule{\linewidth}{0.8pt}\par
\vspace{0.3em}

\begin{algorithmic}[1]
\Require{Lattice model: parameters of the Levin-Wen partition and stabilizers.}
\Ensure{Irreducible operators (type-II and type-III operators) and their weights.}
\State Input the lattice-model information.
\State Define the projection operation $\Pi$, and construct the stabilizers bulk generated by ${\{S_j\}}_{j\in\alpha}$ and the stabilizers ebulk generated by ${\{S_j\}}_{j\in\beta}$.
\State Calculate the syndromes Syndr with respect to the stabilizers ebulk, and use Gaussian elimination to extract the syndrome-free operators ComOpVec.
\State Use Gaussian elimination to identify independent irreducible operators logOpVec in ComOpVec that cannot be generated by the stabilizers bulk.
\State Use a greedy algorithm to reduce the weights of the irreducible operators logOpVec as much as possible using the stabilizers bulk, obtaining lnOpVec.
\State Use Gaussian elimination to distinguish type-II and type-III operators in lnOpVec, and separate the long-range local and long-range nonlocal components of the latter.
\State Output all irreducible operators and their weights.
\end{algorithmic}

\vspace{0.3em}
\noindent\rule{\linewidth}{0.8pt}\par

\FloatBarrier
\bigskip

We now embed the subregion $ABC$ specified by the Levin-Wen partition into a subregion $D$ with disk topology. We require that the distance from the boundary of the subregion $D$ to the outer boundary of $ABC$ always exceed the spatial extent of every stabilizer generator. For convenience of presentation, suppose that $D$ is a $d \times d$ square region. Let $M_{i,j}$ be a matrix with entries $m_{kl}={\delta}_{ik}{\delta}_{jl}$. We can then define the map ${\mathbb{Z}}_2[x,y]\rightarrow M_d({\mathbb{Z}}_2),{\sum}_{m,n}c_{mn}x^my^n\mapsto {\sum}_{m,n}c_{mn}M_{m,n}$, under which polynomial multiplication corresponds to matrix convolution. Here, ${\mathbb{Z}}_2[x^{\pm},y^{\pm}]$ has been simplified to ${\mathbb{Z}}_2[x,y]$ by choosing a suitable reference point.\footnote{Note that some operations, such as products involving the symplectic form, still require extending ${\mathbb{Z}}_2[x,y]$ to ${\mathbb{Z}}_2[x^{\pm},y^{\pm}]$. These operations must be treated separately.}
\par{We also construct a projection operation $\Pi$, which projects operators defined on $D$ onto operators supported only on $ABC$ and allows us to distinguish the stabilizer-generator index sets $\alpha$ and $\beta$. Finally, Gaussian elimination over $\mathbb{Z}_2$ determines whether a given operator can be generated by a specified set of stabilizers. The complete procedure is presented in Algorithm \ref{alg:1}.

As examples, we calculate the IC structure of the toric code, the color code~\cite{HBomMAMar06,AKubBYosFPas15}, the 1-shifted toric code, the $(3,3)$-BB code~\cite{SBraAWCroJMGamDMasPRalTJYod24}, and the modified $(3,3)$-BB code to analyze their TEE. The shifted toric code can be obtained by applying a Dehn twist to the toric code using CNOT gates~\cite{NPBreCVuiECamAKriBMTer17,ESwaTJOConTJYod26}. The modified $(3,3)$-BB code is a variant of the $(3,3)$-BB code that we construct and that has a more complex IC structure. The stabilizer generators of these quantum codes are given below:\\

\textit{1.toric code:}

\textit{X-stabilizer ${(y+xy,x+xy,0,0)}^T$,}

\textit{Z-stabilizer ${(0,0,1+y,1+x)}^T$.}\\

\textit{2.color code:}

\textit{X-stabilizer ${(1+y+xy,1+x+xy,0,0)}^T$,}

\textit{Z-stabilizer ${(0,0,1+y+xy,1+x+xy)}^T$.}\\

\textit{3.1-shifted toric code:}

\textit{X-stabilizer ${(y^2+xy^2,x+xy,0,0)}^T$,}

\textit{Z-stabilizer ${(0,0,y+y^2,1+x)}^T$.}\\

\textit{4.$(3,3)$-BB code:}

\textit{X-stabilizer ${(1+xy^3+x^2y^3,1+y+x^3y^2,0,0)}^T$,}

\textit{Z-stabilizer ${(0,0,y+x^3y^2+x^3y^3,x+x^2+x^3y^3)}^T$.}\\

\textit{5.modified $(3,3)$-BB code:}

\textit{X-stabilizer ${(1+x+xy^3+x^2y^3,1+y+x^3y+x^3y^2,0,0)}^T$,}

\textit{Z-stabilizer ${(0,0,y+y^2+x^3y^2+x^3y^3,x+x^2+x^2y^3+x^3y^3)}^T$.}\\

\begin{widetext}
\begin{table*}[!ht]
  \centering
  \label{tab:stabilizer}
  \begin{tblr}{hlines}
    quantum code & nonlocal correlation & local correlation & mixed correlation & TEE & sTEE\\
    toric code & 36,40 & / & / & 1 & 0\\
    color code & 54,54,56,56 & / &/ & 2 & 0\\
    1-shifted toric code & 38,40  & 20 &/ &1.5 & 0.5\\
    $(3,3)$-BB code & {68,76,76,78, 80,80,82,82,\\ 84,90,92,100, 102,102,102,106} &40&100 & 9 & 1\\
    modified $(3,3)$-BB code & {36,40,40,44, 44,76,88,88,\\ 88,90,90,94, 94,98,102,102,\\ 102,104,106, 110,110,110} &28&28,28,108 & 13 & 2\\
    \bottomrule
  \end{tblr}
  \caption{The IC structure of the quantum codes, each defined on a square torus with outer and inner dimensions of $19 \times 19$ and $9 \times 9$, respectively. Each number in the table is the weight of an irreducible operator. The second column lists ``pure'' type-III operators, which contribute to the genuine excitations of the system. The third and fourth columns list type-II operators and ``mixed'' type-III operators, respectively, which contribute to sTEE. Following Sec.~IV.B and Theorem~\ref{theorem1}, we obtain the values in the table by assigning each irreducible operator a contribution of $0.5$ to either the genuine or the spurious component of TEE. The reported TEE includes sTEE.}
\end{table*}
\end{widetext}

Using the algorithm described above, we obtain the IC structure for these stabilizers, as shown in Table~\ref{tab:stabilizer}. In addition, the table reveals both the TEE and the sTEE contributions for these codes.

\section{Discussion}

In this work, we analyzed how TEE in stabilizer codes arises from the structure of long-range correlation characterized by IC. We established a mathematical connection between TEE and IC and showed how long-range local correlation enters TEE as sTEE. We also used a simplified algorithm to calculate TEE and sTEE in several common examples.

TEE removes contributions from short-range correlation by taking a linear combination of entanglement entropies, but our decomposition of TEE shows that the remaining long-range correlation can include a local component. This long-range local correlation contributes to TEE and gives rise to sTEE. We expect to encounter this situation increasingly often in studies of stabilizer codes, as modifying stabilizers by introducing additional interactions to improve code efficiency has become an important means of making quantum codes practical. In future work, we hope to use this approach to connect nonlocal quantum information with quantum code design and develop a new method for optimizing quantum codes. Another direction is to extend the relationship among TEE, sTEE, and IC to more general topologically ordered systems, with the aim of gaining a broader and more fundamental understanding of long-range entanglement in topological order.

\bibliographystyle{apsrev4-2} \bibliography{ref}
\end{document}